\documentclass[10pt,
twocolumn,
amsmath,
amssymb,
aps,
prmaterials,
fleqn,
superscriptaddress,
]{revtex4-2}

\usepackage[version=3]{mhchem} 
\usepackage[fontsize=10pt]{fontsize}
\usepackage[utf8]{inputenc} 
\usepackage[T1]{fontenc}
\usepackage{amsmath, amssymb}
\usepackage{graphicx}
\usepackage{siunitx}
\usepackage{xcolor}
\usepackage{tikz}
\usepackage[normalem]{ulem}
\usepackage{tabularx}
\usepackage{multirow}
\usepackage{xr}
\usepackage[labeled, resetlabels]{multibib}
\DeclareSIUnit\angstrom{\text{Å}}
\usepackage{hyperref}
\usepackage{cleveref}

\makeatletter
\input{SI-lables.aux}
\makeatother

\newcolumntype{C}[1]{>{\centering\arraybackslash\hspace{0pt}}p{#1}}
\newcolumntype{Y}{>{\raggedright\arraybackslash}X}

\begin{document}

\author{Henry Thake}
\affiliation{Department of Chemistry, University of Warwick, Coventry CV4 7AL, United Kingdom}

\author{Lukas H{\"o}rmann}
\affiliation{University of Vienna, Faculty of Physics, Kolingasse 14-16, Vienna, Austria}

\author{Matthew Stoodley}
\affiliation{Department of Chemistry, University of Warwick, Coventry CV4 7AL, United Kingdom}
\affiliation{Diamond Light Source, Harwell Science and Innovation Campus, Didcot OX11 0DE, United Kingdom}
 
\author{Reinhard J. Maurer}
\email{reinhard.maurer@univie.ac.at}
\affiliation{University of Vienna, Faculty of Physics, Kolingasse 14-16, Vienna, Austria}
\affiliation{Institute of Physical Chemistry, University of Göttingen, Göttingen 37077, Germany}
\affiliation{Max Planck Institute for Multidisciplinary Sciences, Am Fassberg 11,
37077 Göttingen, Germany}

\title{Artefacts in binding energy curves of conjugated molecules adsorbed at metal surfaces: Balancing exchange repulsion and long-range dispersion}

\begin{abstract}

The interplay of dispersion, charge transfer, and exchange repulsion define the equilibrium adsorption structure, the formation energy curve and the electrostatic properties of molecular adsorbates at surfaces. Many combinations of density functional approximations and dispersion corrections are available for modelling hybrid inorganic/organic interfaces with density functional theory. Here, we investigate a range of such combinations and their ability to predict consistent formation energy curves and electrostatic properties for conjugated polyaromatic molecules at metal surfaces. We identify characteristic features of charge-transfer processes, notably in the form of kinks in the formation energy curve and non-monotonic regions in the work function change. Some functional combinations provide unbalanced descriptions, leading to artificial adsorption wells for weakly bonded adsorbates. For adsorbates bound close to the substrate surface, unbalanced descriptions can lead to inconsistent representations of charge transfer and the pillow effect. While these effects do not necessarily materialise in errors in adsorption height, they lead to incorrect electrostatic properties, such as the change in work function. We find that the HSE06 functional with the MBD-NL dispersion correction provides the most consistent description for the tested systems and functionals. Clearly, further high-level validation and new density-consistent long-range corrected functionals are needed in the future.
\end{abstract}

\maketitle


\section{Introduction}

The adsorption of organic molecules on inorganic surfaces can significantly alter the properties of both the substrate and adsorbate, including the work function \cite{wagner2019quantitative, klein2019molecule, ishii1999energy, jeindl2022much, schramm2025unveiling}, the electronic core states \cite{kohn1965self, hohenberg1964inhomogeneous, totani2024evidence, hall2023characterizing}, the vibrational modes \cite{thake2026prediction, hormann2025vibrational} and the frontier molecular orbitals (FMOs) \cite{ishii1999energy, catao2017stability, klein2019molecule, klein2021topology}. Variation in such properties plays a fundamental role in fields such as on-surface synthesis \cite{clair2019controlling, sun2018surface, mendez2011surface, ruffieux2016surface, talirz2016surface}, heterogeneous catalysis \cite{schlogl2015heterogeneous, friend2017heterogeneous, fechete2012past, chen2020computational, liu2005origin}, and technology \cite{garrett1955physical, thake2025first, thake2025mechanistic, duke1996semiconductor}, to name but a few. The high degree of sensitivity of electronic properties of interfaces to both the adsorption site \cite{totani2024evidence, thake2026prediction, hormann2025vibrational, hormann2020reproducibility, hofmann2021first, tautz2002comparison} and the adsorption height \cite{ferri2015electronic, michaelides2003resolution} highlights the need to achieve a balanced and accurate description of geometry, electronic structure and the stability of interfaces.

The issue with modelling hybrid inorganic/organic interfaces, particularly those involving metallic surfaces, is the disparity between the two local environments: the localised/delocalised bonding and different magnitude of exchange and electron correlation effects that arises at the interface \cite{maurer2015many, hofmann2021first}. The interface itself is made up of a diverse range of interactions: the metallic bonding of the substrate has long-range periodicity delocalised away from individual atoms, while the covalent bonding of the adsorbate is, by comparison, heavily localised on a few atomic centres within the molecule \cite{perdew1996generalized, heyd2003hybrid, krukau2006influence, hofmann2021first}. 

As a molecule approaches a surface, its electron density overlaps with the substrate, leading to Pauli repulsion. In the absence of orbital hybridisation, this repulsion alongside non-local van der Waals (vdW) forces entirely dominates the interaction, resulting in physisorption \cite{maurer2015many, maurer2016adsorption, hofmann2021first, klein2019molecule, schramm2025unveiling}. Conversely, the adsorbate and substrate may strongly interact, where hybridisation between the localised molecular orbitals and the delocalised metallic bands leads to chemisorption. Even in chemisorbed systems, vdW interactions still play an important role in stabilising the interface \cite{hormann2020reproducibility, schramm2025unveiling}. Hybridisation and level alignment govern the degree and direction of interfacial charge transfer.\cite{maurer2015many, maurer2016adsorption, hofmann2021first} Permanent or induced dipoles of the adsorbate interact electrostatically with the inherent dipole of the surface (caused by the overspill of the electron density into the vacuum) \cite{lang1970theory, lang1971theory}. This myriad of interactions shifts the local work function, realigns the energy levels, and governs the resulting interfacial charge redistribution. Only by accurately capturing all of these interactions can the adsorption geometry, potential energy surface (PES), and the electronic properties (such as the work function) be described correctly.

Simulating an inorganic/organic interface undergoing physisorption and chemisorption requires a single method capable of capturing the many interactions involved in describing the adsorption process \cite{hofmann2021first}. Such a method must accurately model physical (adsorption geometries and atomic structure) and electronic properties (energetics, work function, and electronic structure), as well as the interplay between them. To understand how current methods perform at interfaces, we explore the electronic response in- and out-of-equilibrium. Since equilibrium energies and adsorption heights have been discussed on numerous occasions \cite{maurer2016adsorption, liu2015quantitative, maurer2015many, hormann2020reproducibility, liu2013structure, gautier2015molecular, lee2012benchmarking, li2012molecular, ehrlich2011system, jiang2017tuning, stoodley2024structure}, we turn most of our focus to the out-of-equilibrium energetics and the change in the work function to probe both the behaviour and stability of the electron density. 

The default exchange-correlation functional choice for modelling interfaces has typically been PBE with some choice of long-range dispersion correction \cite{perdew1996generalized, klein2019molecule, hall2023characterizing}. The optimal choice of the dispersion correction depends on the system in question and the properties of interest \cite{liu2015quantitative, maurer2015many, liu2013structure, gautier2015molecular, lee2012benchmarking, li2012molecular, ehrlich2011system}. More recent benchmarks have suggested that further improvements can be obtained when moving to hybrid functionals, although this improvement is dependent on the quality of the dispersion correction employed \cite{maurer2016adsorption, hormann2020reproducibility, jiang2017tuning, stoodley2024structure}. 
In the limiting case, these vdW corrections account for all of the bonding interaction for physisorbed molecules and are a major contribution to chemisorption \cite{thake2026prediction, thake2025first, stoodley2024structure, rohlfing2007adsorption, maurer2016adsorption}. The simplest treatment of dispersion interactions is based on pairwise additive van der Waals interactions applied directly on top of DFT results, where the strength of each interaction is governed by an empirical $\frac{C_6}{R^6}$ term. At short-range separation, the over-binding nature of these corrections is partially accounted for through Becke-Johnson (BJ) damping \cite{becke2005exchange, grimme2011effect, grimme2012supramolecular, ruiz2016density}. More recent van der Waals corrections have moved to many-body dispersion descriptions based on quantum Drude oscillators \cite{hermann2020density}. 

Here, we examine the adsorption of a series of aromatic alternant and non-alternant hydrocarbons adsorbed on the Cu(111) surface. The systems are chosen as they exhibit a mixture of adsorption mechanisms, serving as a benchmark for both exchange-correlation (xc) functionals and dispersion corrections.
The two pairs of isomers we consider (see \cref{fig:overview}e) are well-characterised experimentally over a range of properties, including quantitative determination of adsorption heights based on X-ray standing wave (XSW) measurements\cite{klein2019molecule, stoodley2024growth, klein2024probing} and desorption energies with temperature programmed desorption\cite{ruppenthal2025surface, kachel2020chemisorption}. The non-alternant molecules, azulene and azupyrene, adsorb at heights just above the sum of the covalent radii of the substrate and the adsorbate atoms (\SI{2.08}{\angstrom} \cite{cordero2008covalent}), consistent with chemisorption; the alternant counterparts, naphthalene and pyrene, adsorb at much greater heights, closer to the sum of the van der Waals radii (\SI{3.10}{}--\SI{4.25}{\angstrom} \cite{bondi1964van, batsanov2001van, alvarez2013cartography, charry2024van}), more consistent with physisorption \cite{klein2019molecule, stoodley2024growth, ruppenthal2025surface}. In the following, azulene and azupyrene are collectively referred to as the chemisorbing molecules, while naphthalene and pyrene are referred to as the physisorbing molecules.
The xc functionals examined are PBE \cite{perdew1996generalized} and the hybrid functional HSE06 \cite{heyd2003hybrid, krukau2006influence}. Regarding dispersion corrections, we consider vdW$^{\mathrm{surf}}$ \cite{ruiz2016density}, D3 \cite{grimme2011effect, grimme2012supramolecular}, and MBD-NL \cite{ambrosetti2014long, hermann2020density}. The self-consistent (SC) implementation of the vdW$^{\mathrm{surf}}$ method (vdW$^{\mathrm{surf}}_{\mathrm{SC}}$) is also used\cite{ferri2015electronic}.
We aim to assess how consistently adsorption structure and electrostatic properties, particularly the change in work function upon adsorption, are described at the equilibrium adsorption height and out of equilibrium.


\section{Methods}

\begin{figure}[t]
    \centering
    \includegraphics[width=3in]{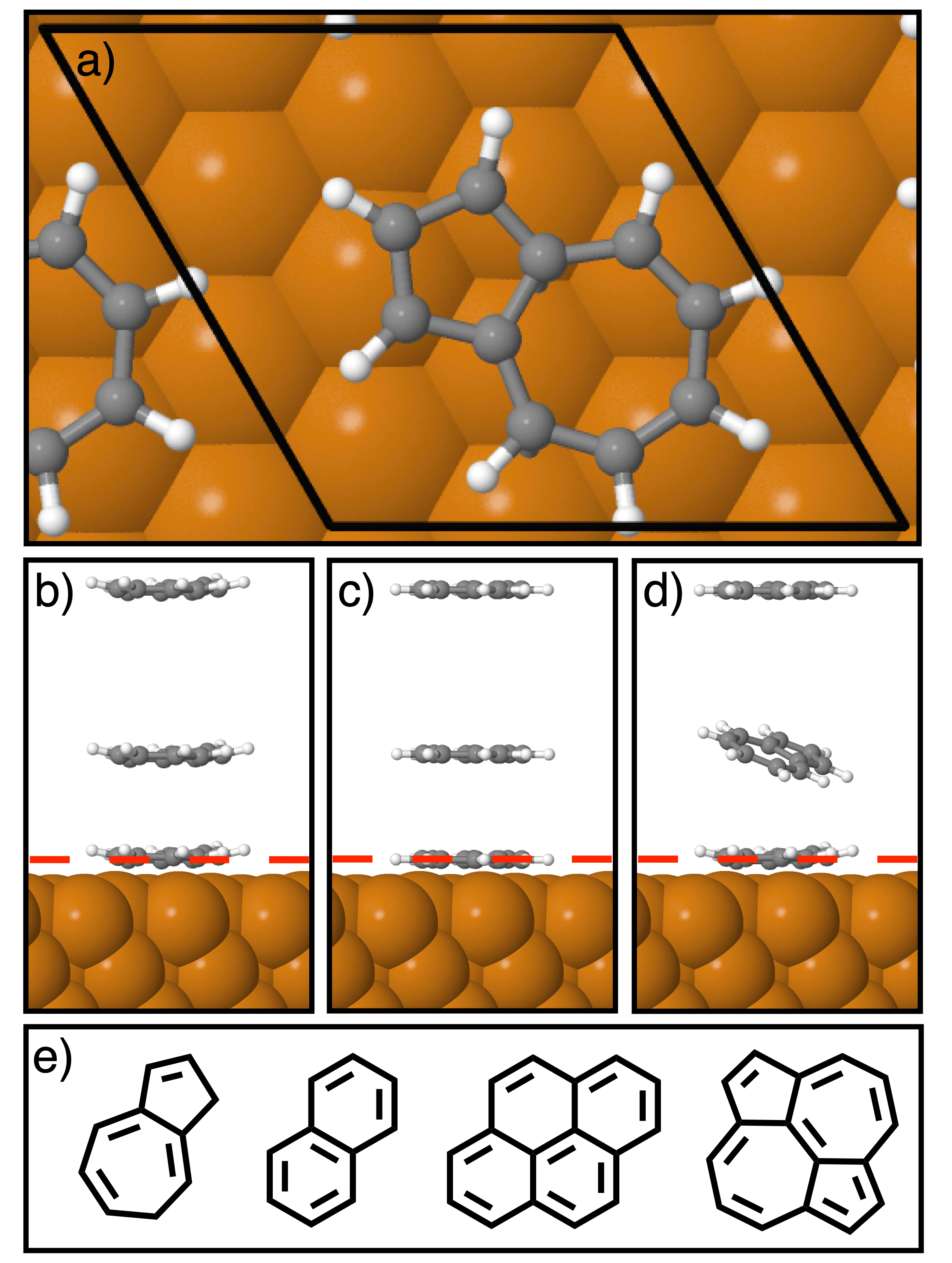}
    \caption{a) An overview of the Cu(111)-azulene system, with the $(2\sqrt{3}\times2\sqrt{3})-R30$ unit cell highlighted. b-d) The different methods of determining the formation energy curves, with molecules at the equilibrium height (indicated by the red dashed line) and at other adsorption heights along the formation energy curve: b) rigidly translating the equilibrium adsorbate geometry, c) rigidly translating the gas-phase adsorbate geometry, and d) fully relaxing the system at each adsorption height. e) The adsorbates, left to right: azulene, naphthalene, pyrene and azupyrene.}
    \label{fig:overview}
\end{figure}

\paragraph*{DFT.} DFT calculations were performed using the all-electron atomic-orbital FHI-aims code (version 240926) \cite{blum2009ab}. All calculations were performed employing the ``tight'' basis set with the internal default tight settings for the integration grid and basis functions, but with the cut-off potential of the upper substrate layers increased to achieve a converged description of the work function. Scalar relativistic effects are considered with the atomic ZORA method \cite{van1994relativistic, van1999geometry} (see \cref{sec:DFT} for an example input file). Periodic calculations were performed on eight-layer asymmetric slabs using the periodic slab approach on $6\times6\times1$ and $7\times7\times1$ Monkhorst-Pack meshes \cite{monkhorst1976special} for the $(4\times4)$ and $(2\sqrt3\times2\sqrt3)-R30$ supercells (\cref{fig:overview}a), respectively. These correspond to adsorbate coverages of \SI{1.1}{nm^{-2}} and \SI{1.5}{nm^{-2}} (see \cref{Fig:BM} for lattice constants), consistent with previous theoretical models and the coverages observed in experiment (\cref{Tab:Coverage}) \cite{klein2024probing, wang2001adlayer, yamada2010novel, kachel2020chemisorption, klein2019molecular}. The supercells were constructed with a \SI{100.0}{\angstrom} lattice constant perpendicular to the surface, providing a vacuum region of at least \SI{75}{\angstrom}; dipole and multipole corrections were used. Two exchange-correlation functionals were used: PBE \cite{perdew1996generalized} and HSE06 \cite{heyd2003hybrid, krukau2006influence}. The two functionals were combined with different long-range dispersion correction approaches, namely: vdW$^{\mathrm{surf}}$\cite{ruiz2016density}, MBD-NL \cite{hermann2020density} and D3 \cite{grimme2010consistent, grimme2011effect}. For single-point calculations, both the SC and non-SC implementations of vdW$^{\mathrm{surf}}_{\mathrm{(SC)}}$ \cite{ferri2015electronic} were used. The D3 dispersion corrections, in combination with Becke-Johnson (BJ) damping \cite{becke2005exchange, grimme2011effect, grimme2012supramolecular}, were augmented onto the DFT energies using Python scripts that leverage ASE \cite{larsen2017atomic}. 
The geometry optimisations were performed with the Broyden-Fletcher-Goldfarb-Shanno algorithm \cite{broyden1970convergence, fletcher1970new, goldfarb1970family, shanno1970conditioning} until a maximum residual force component per atom of $5\times10^{-3}$~eV~\si{\angstrom}$^{-1}$ was obtained; the electronic convergence criterion was set at $1\times10^{-5}$~$e$~\si{\angstrom}~$^{-3}$ for the electron density. The geometry optimisations were performed with the bottom six layers of the eight-layer copper slab constrained in bulk-truncated positions; the constrained atoms were treated with ``light'' basis sets for the structure relaxation only.\\

\paragraph*{Adsorption curves.} 

The adsorption curves were determined using three different methods (\cref{fig:overview}b-d). In the primary method (\cref{fig:overview}b), the geometry at each height was taken to be the minimum-energy adsorption structure with the adsorbate rigidly translated along the orthogonal vector to the surface $\textbf{z}$. Only a single-point calculation was performed at the corresponding adsorption heights. The second method (\cref{fig:overview}c) applied a rigid translation to the molecule in its relaxed gas-phase geometry (coplanar to the substrate layers) along $\textbf{z}$. Both methods can be seen as limiting cases of rigidly translating the gas-phase or the adsorbed molecule. Finally, we calculated relaxed formation energy curves (\cref{fig:overview}d) where a geometry optimisation was performed at each point along the formation energy curve. The positions of two carbon atoms in the molecule were constrained to minimise tilting of the adsorbate during the relaxation. While method one results in an artificial description of the full potential energy surface at large molecule-surface separation, it provides a better description around the adsorption minimum than translating the gas-phase adsorbate (method two). It also only requires a fraction of the cost of a full structure relaxation at fixed height (method three). Thus, method one enables the efficient analysis of qualitative trends of formation energy curves predicted by different DFT+vdW combinations.

For all three methods, the adsorption curves were determined using the same discrete set of adsorption heights: each \SI{0.1}{\angstrom} between 1.5 and \SI{5.0}{\angstrom} and then every \SI{0.5}{\angstrom} up to \SI{10.0}{\angstrom}. Structure optimisations relax the upper two layers of the surface slab, but the adsorption heights were determined in relation to the (virtual) bulk truncated surface to enable direct comparison to X-ray standing wave (XSW) measurements \cite{woodruff1998normal, woodruff2020xray, zegenhagen1993surface, mercurio2014xray}. The XSW adsorption height is determined from the vector sum of the phase of each carbon atom in the adsorbate relative to a standing wave normal to the surface with a wavelength equal to that of the interlayer spacing of the bulk substrate. In the calculations, we determine the molecular adsorption height as the distance with respect to the bulk truncated slab. 

There are three metrics that are analysed for the adsorption processes: the adsorption height, the formation energy, and the change in work function. The respective methods by which these three values are determined are described below.\\

\paragraph*{Formation energy and anharmonicity.} 

The formation energy ($E_F$) at each adsorption height was determined from the difference in total energy between the combined substrate-adsorbate system ($E_{\mathrm{sys}}$) and the sum of the total energies of the isolated clean substrate ($E_{\mathrm{sub}}$) and the isolated gas-phase adsorbate ($E_{\mathrm{ads}}$):
\begin{equation}\label{eq:E_F}
E_F = E_{\mathrm{sys}} - E_{\mathrm{sub}} - E_{\mathrm{ads}}    
\end{equation}
The formation energy, as described, accounts only for the electronic contribution to adsorption, neglecting any entropic or enthalpic contribution. The zero-point energy (ZPE) contributions are neglected.

The shape of the formation energy curve around the adsorption minima was used to determine the anharmonicity of the adsorption wells.
We can model, for a molecule of mass $m$, the form of the potential with the following functional form \cite{rosen1932vibrations}:
\begin{equation}\label{eq:pot_poly}
    V(z) = B \tanh{\left(\frac{z_0-z}{d}\right)} - C\,\mathrm{sech}^2\left(\frac{z_0-z}{d}\right)
\end{equation}
Here, we take the more general form of the Rosen-Morse potential, which augments the original Morse potential \cite{morse1929diatomic} for polyatomic molecules. This augmentation captures the fact that polyatomic species are less rigid than diatomic molecules, exhibiting a shallower binding well. From fitting $E_F$ (\cref{eq:E_F}) to the polyatomic Rosen-Morse potential (\cref{eq:pot_poly}), the anharmonicity constant, $x_e$, \cite{morse1929diatomic, qadeer2022vibrational} is given by:
\begin{equation}\label{eq:anharm}
    x_e = \hbar \cdot \frac{8C^2+3B^2}{\left(4C^2-B^2\right)\sqrt{32md^2C}}
\end{equation}
\\

\paragraph*{Electronic properties.} 

In addition to the formation energy, the work function of the system was also determined at each adsorption height $z$. The change in the work function ($\Delta\Phi(z)$) was determined from the difference between the upper-surface work functions for the clean substrate ($\Phi_{\mathrm{sub}}(z)$) and the substrate-adsorbate system ($\Phi_{\mathrm{sys}}(z)$):
\begin{equation}
    \Delta\Phi(z) = \Phi_{\mathrm{sys}}(z) - \Phi_{\mathrm{sub}}(z)
\end{equation}
The negative gradient of the formation energy and the change in the work function, termed the binding force and the dipole derivative, were calculated by finite differences applied to the respective splined adsorption curves with a height difference stencil $\Delta z$ of \SI{0.01}{\angstrom}. 
As the work function of the substrate is related to the size of the surface dipole \cite{wagner2019quantitative, schulman1932surface}, the change in the work function with respect to the adsorption height is related to the change in the dipole with respect to adsorption height.

Partitioning of the density of states into the individual molecular orbital contributions was performed using the molecular orbital projected density of states (MODOS) functionality in the FHI-aims code. The results of this partitioning were used to determine the occupancy of the frontier molecular orbitals (FMOs).

\section{Results}

\subsection{Equilibrium properties}

\begin{figure}[t]
    \centering
    \includegraphics[width=3in]{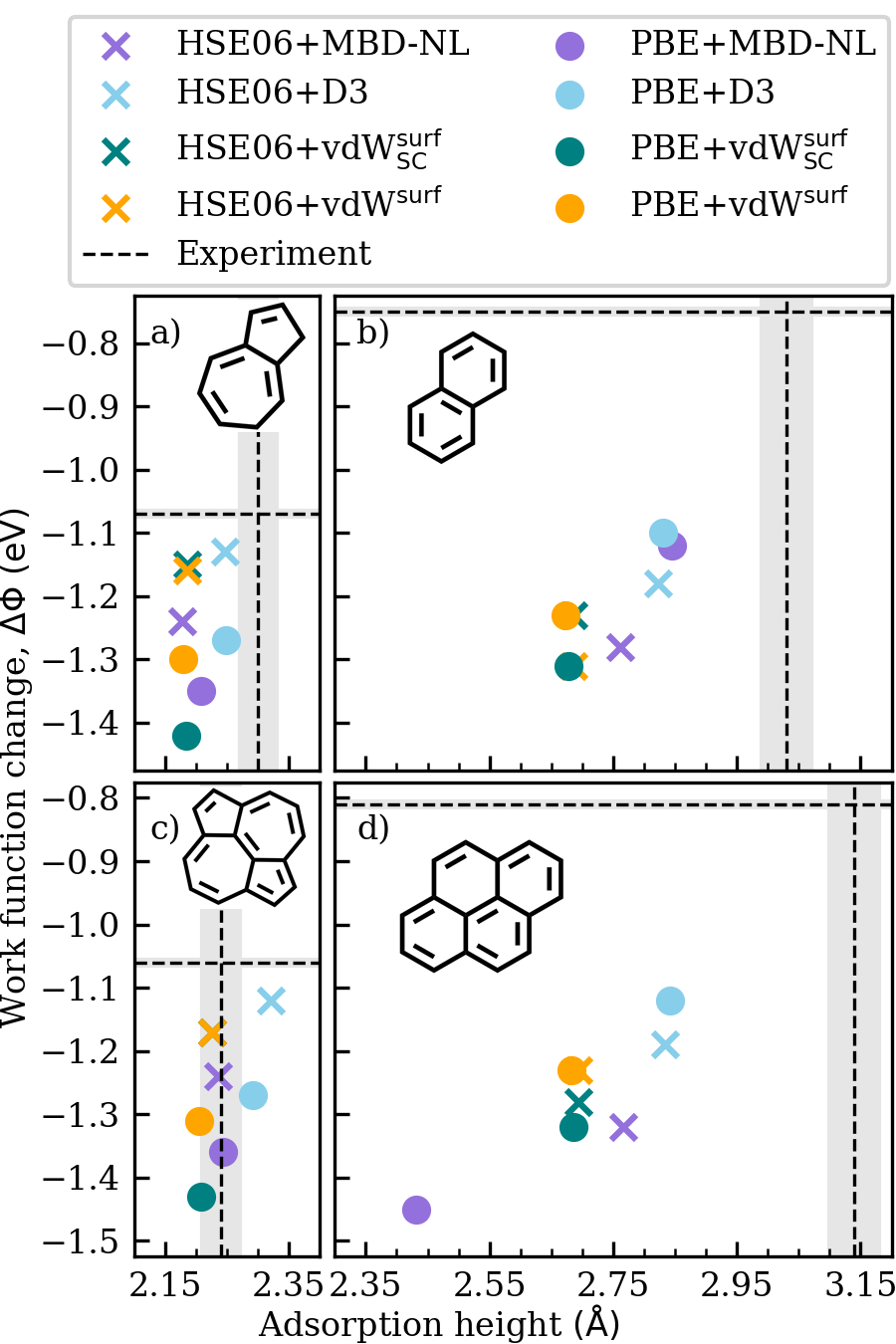}
    \caption{Plots marking the equilibrium adsorption height and the corresponding change in work function for different DFT+vdW methods. The functionals are distinguished by marker shape, the dispersion corrections by marker colour. a) Cu(111)-azulene, b) Cu(111)-naphthalene, c) Cu(111)-azupyrene, d) Cu(111)-pyrene. Breakdowns and errors against experiment are given in \cref{Tab:Height} and \cref{Tab:Work}.}
    \label{fig:minima}
\end{figure}

\paragraph*{Adsorption minima.}
The predicted adsorption heights (\cref{fig:minima}) for both categories of molecules, chemisorbed and physisorbed, were previously benchmarked against experimental adsorption heights from XSW measurements and work function changes from two-photon photoemission (2PPE) measurements \cite{klein2019molecule, klein2024probing, klein2021topology, Duncan2026}. The computed heights for the two chemisorbed molecules agree well across different DFT+vdW combinations (\SI{\pm 0.06}{\angstrom}). Conversely, the calculated heights for physisorbed adsorbates scatter significantly depending on the computational approach (\SI{\pm 0.21}{\angstrom}). Theory and XSW experiments align closely for azulene and azupyrene (\SI{\pm 0.12}{\angstrom}); for the two physisorbed molecules, naphthalene and pyrene, the calculations underestimate the measured adsorption heights by up to \SI{0.7}{\angstrom} (\cref{Tab:Height}).

While we do not find a conclusively ``best'' functional and dispersion correction combination, we can observe trends. First, employing the HSE06 functional yields a modest adsorption height improvement over PBE. Furthermore, in nearly all cases, the D3 correction produces the largest adsorption heights regardless of the underlying functional; for azupyrene, the adsorption height is overestimated even before accounting for finite temperature and zero-point vibrational effects.

Turning to the formation energy, $E_F$ (\cref{Tab:Energy}), we can establish some general behaviour when comparing to temperature-programmed desorption (TPD) experiments \cite{kachel2020chemisorption, ruppenthal2025surface, redhead1962thermal}. PBE generally predicts weaker bonding than HSE06; similarly, MBD-NL systematically predicts weaker bonding than vdW$^{\mathrm{surf}}_{\mathrm{(SC)}}$. The behaviour of D3 is less systematic, with the relative strength varying more strongly with functional and adsorption mechanism than the other dispersion corrections.
We also note that PBE+MBD-NL is, in the case of the adsorption of pyrene, the only method where the predicted $E_F$ is below the measured desorption energy. Due to the anharmonic molecule-surface potential, finite temperature effects commonly increase apparent adsorption heights and reduce average desorption energies. This is particularly problematic for pyrene, where the low $E_F$ is coupled with an especially large error in adsorption height and $\Delta\Phi$ (\cref{fig:minima}d, \cref{sec:res_art}).\\

\paragraph*{Work function.}

In comparison to the results for the adsorption height, we observe a significant spread in $\Delta \Phi$. In the case of the chemisorbed systems, even very similar adsorption geometries produce vastly different changes in the work function. This problem is made more apparent when referenced to the experimental values: all combinations of DFT+vdW (severely) overestimate the change in work function (\cref{Tab:Work}). This is highly problematic, as it implies that adsorption geometries that reproduce experiment do not necessarily yield realistic electronic structures, and that the electronic structure is highly sensitive to the subtle structural changes that arise from using different dispersion corrections. For physisorbed molecules, the overestimation of the work function scales almost linearly with the extent of the underestimation of the adsorption heights. We will show (\cref{sec:res_wf}) the extent to which this dependence arises from the pillow effect -- the reduction of the work function due to wave function orthogonalisation upon adsorption. This linear dependence does not, however, justify the surprising similarity between the changes in the work function for physisorbed and chemisorbed molecules. The change in work function for physisorption matches or, for HSE06, exceeds that for chemisorption. To understand the behaviour of the work function as adsorbate height varies, we must move from only looking at the equilibrium position to the full adsorption height profile.

\subsection{Formation energy curves}

\begin{figure*}
    \centering
    \includegraphics[width=6.25in]{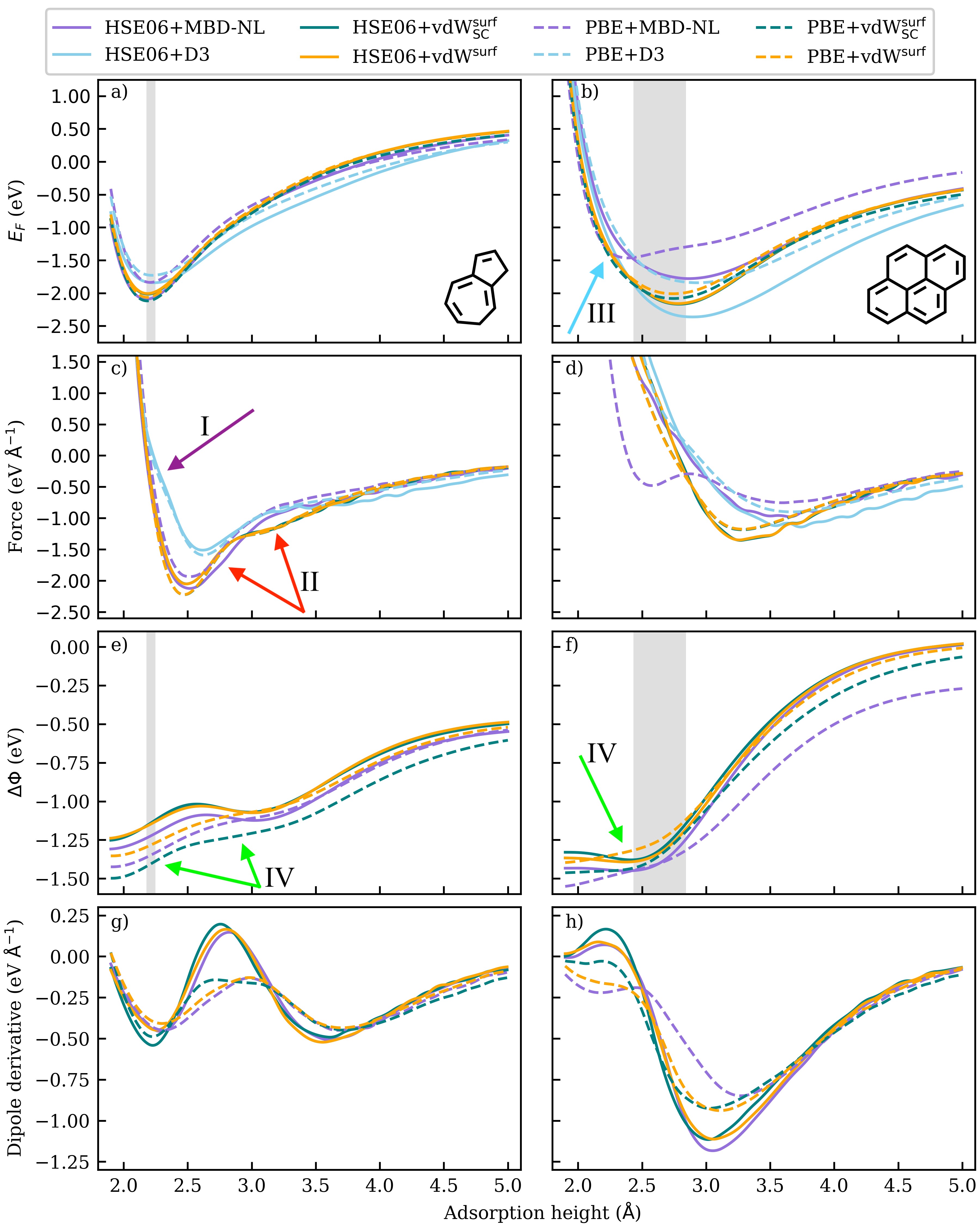}
    \caption{a-b) Formation energy, c-d) binding force, e-f) work function curves, and g-h) dipole derivative curves determined from finite difference methods for Cu(111)-azulene (left) and Cu(111)-pyrene (right). Solid lines are calculated with HSE06, dashed lines with PBE; colour indicates the dispersion correction and matches that of \cref{fig:minima}. Kinks in the binding force and formation energy curves are indicated with arrows. All curves are determined by rigid translation of the adsorbate from the minimum-energy adsorption geometry. The shaded regions indicate the range of adsorption heights for the different DFT+vdW combinations. I) The close-to linear region of the D3 binding force curves close to zero. II) Kinks in the binding force curves. III) The minimum of the PBE+MBD-NL curve for pyrene. IV) Additional inflexion points in the $\Delta\Phi$ curves.}
    \label{fig:curves}
\end{figure*}

Electronic properties, such as $\Delta \Phi$, are governed by adsorption geometries, especially the adsorption height \cite{ferri2015electronic, michaelides2003resolution, hofmann2021first, hormann2020reproducibility, tautz2002comparison}.
We discuss this in detail for azulene and pyrene, which are chemisorbed and physisorbed, respectively.
For azulene, we observe (\cref{fig:minima}) all functionals yield a consistent description of adsorption heights, but differ in their prediction of the work function; for pyrene, the range of predicted adsorption heights varies much more, but results in a similar range of predicted work functions. Focusing on the adsorption of these two molecules (\cref{fig:curves}), we will determine the origin of the electronic instability with respect to adsorption height and show that this can ultimately lead to the creation of artificial wells in the PES (\cref{sec:res_art}). For additional data on naphthalene and azupyrene, see \cref{Fig:SI_Curves}.\\

\paragraph*{Energy versus height.}
The formation energy curves of azulene and pyrene (\cref{fig:curves}a, b) show juxtaposed trends between the different adsorption mechanisms. For azulene, the formation energy curves exhibit equilibrium adsorption heights ($\Delta h=$~\SI{7.0}{pm}) and formation energies ($\Delta E_F=$~\SI{0.38}{eV}) in a narrow range. In contrast, the physisorbing molecule pyrene shows substantial variation not only in the location of the adsorption minima ($\Delta h=$~\SI{41.0}{pm}), but also in their depth ($\Delta E_F=$~\SI{0.89}{eV}). The discrepancies across methods are also observed at short- and intermediate-range separations along the formation energy curve. For azulene, the energies predicted by different methods differ similarly at any height above the surface. In contrast, for pyrene, the shape of the potential wells is much more varied, and the error between different combinations of DFT+vdW fluctuates up to \SI{1}{eV} depending on the adsorption height.
Despite the dissimilarity in the shapes of the potentials, some general trends exist across the two adsorption mechanisms: (i) HSE06 generally produces deeper adsorption wells than PBE, (ii) MBD-NL wells are the shallowest, and (iii) D3 is the most dependent on the functional and adsorption mechanism.\\

\paragraph*{Anharmonicity.}
By fitting the shape of each formation energy curve to the polyatomic Rosen-Morse potential (\cref{eq:pot_poly}), overall trends can be determined in the anharmonicity constant $x_e$. 
While anharmonicity values vary for all systems, chemisorbed molecules are described more consistently than physisorbed molecules (\cref{Tab:Anharm}).
For any given choice of functional, D3 gives the most harmonic potentials, especially when paired with HSE06 where $x_e$ is typically 15--$20~\%$ lower than what the other dispersion corrections give. The variance between the other dispersion corrections, in contrast, is $\pm$5$\%$. The anharmonicity of the adsorption curves is made more noticeable when looking at the gradient of the formation energy curves (\cref{fig:curves}c, d), termed the binding force curves. The weak anharmonicity of the D3 curves is particularly apparent in the case of azulene, where the binding force is weaker and more linear left and right of the minimum (\cref{fig:curves}c, arrow I). 
Additional features are also visible in the formation energy and force curves predicted with different combinations of functional and dispersion corrections (\cref{fig:curves}b, c arrows II, III). These artefacts will be discussed below (\cref{sec:res_art}).

\subsection{Work function curves
\label{sec:res_wf}}

For all four adsorbates considered, the equilibrium $\Delta\Phi$ spanned at least \SI{250}{meV} between the combinations of DFT+vdW. By analysing the variation in work function with adsorbate height (\cref{fig:curves}e, f), we find that the variations have different origins for chemisorption and physisorption. For pyrene, the wide range of $\Delta\Phi$ is consistent with the spread of equilibrium adsorption heights that the different methods predict. The change in work function depends almost linearly on the adsorption height (as can also be seen in \cref{fig:minima}b, d), suggesting that the error against experiment would be strongly reduced if the predicted adsorption height were larger and closer to experiment. We observe a similar adsorption height dependence for naphthalene (\cref{Fig:SI_Curves}).

For azulene, all methods predict a similar adsorption height, but the predicted $\Delta\Phi$ differ significantly. The behaviour of $\Delta \Phi$ (\cref{fig:curves}e, f) differs significantly between the two functionals, regardless of vdW correction: If PBE is used, $\Delta\Phi$ changes strictly monotonically when increasing adsorption height, while HSE06 yields non-monotonic curves with a second minimum of $\Delta\Phi$ at larger distance. 
Although the PBE $\Delta\Phi$ curves remain monotonic, we note that there are inflexion points in these curves (\cref{fig:curves}~IV). At adsorption heights below these additional inflexion points, the difference between the HSE06 and PBE work functions is the greatest, hence the range of equilibrium values observed above. The (non-)monotonic change in $\Delta\Phi$ is observed for physisorbing systems at lower adsorption heights, occurring only below \SI{2.5}{\angstrom} molecule-surface separation. 

To better appreciate the dependence of work function change with adsorption height, we examine the negative gradient of $\Delta\Phi$, termed the dipole derivative (\cref{fig:curves}g, h). 
The dipole derivative is of particular importance as the turning points in this curve indicate the onset of different processes that contribute to the adsorption dipole (\cref{sec:res_hyb}).
For azulene, the dipole derivative curves exhibit a double-well shape with a local maximum at an adsorption height between \SI{2.5}{} and \SI{3.0}{\angstrom}. For pyrene, the local maxima are shifted to a lower height ($\sim$\SI{2.2}{\angstrom}).
The dipole derivatives produced by HSE06 have larger maxima than those of PBE, resulting in the non-monotonic behaviour of $\Delta\Phi$ for the former. 
Considering the clearest case, azulene (\cref{fig:curves}g), the dipole derivative maxima align with the location of the kinks in the binding force curves (\cref{fig:curves}c II, \cref{sec:res_art}). 
Additionally, for azulene, we observe a prominent variation in the equilibrium $\Delta\Phi$ beyond the \SI{5}{meV~pm^{-1}} of the dipole derivative. This variation, particularly when only the dispersion correction is changed, implies that the electronic structure is highly sensitive to small changes in geometric structure.

\subsection{Adsorbate-substrate hybridisation}\label{sec:res_hyb}

\begin{figure*}[t]
    \centering
    \includegraphics[width=6.25in]{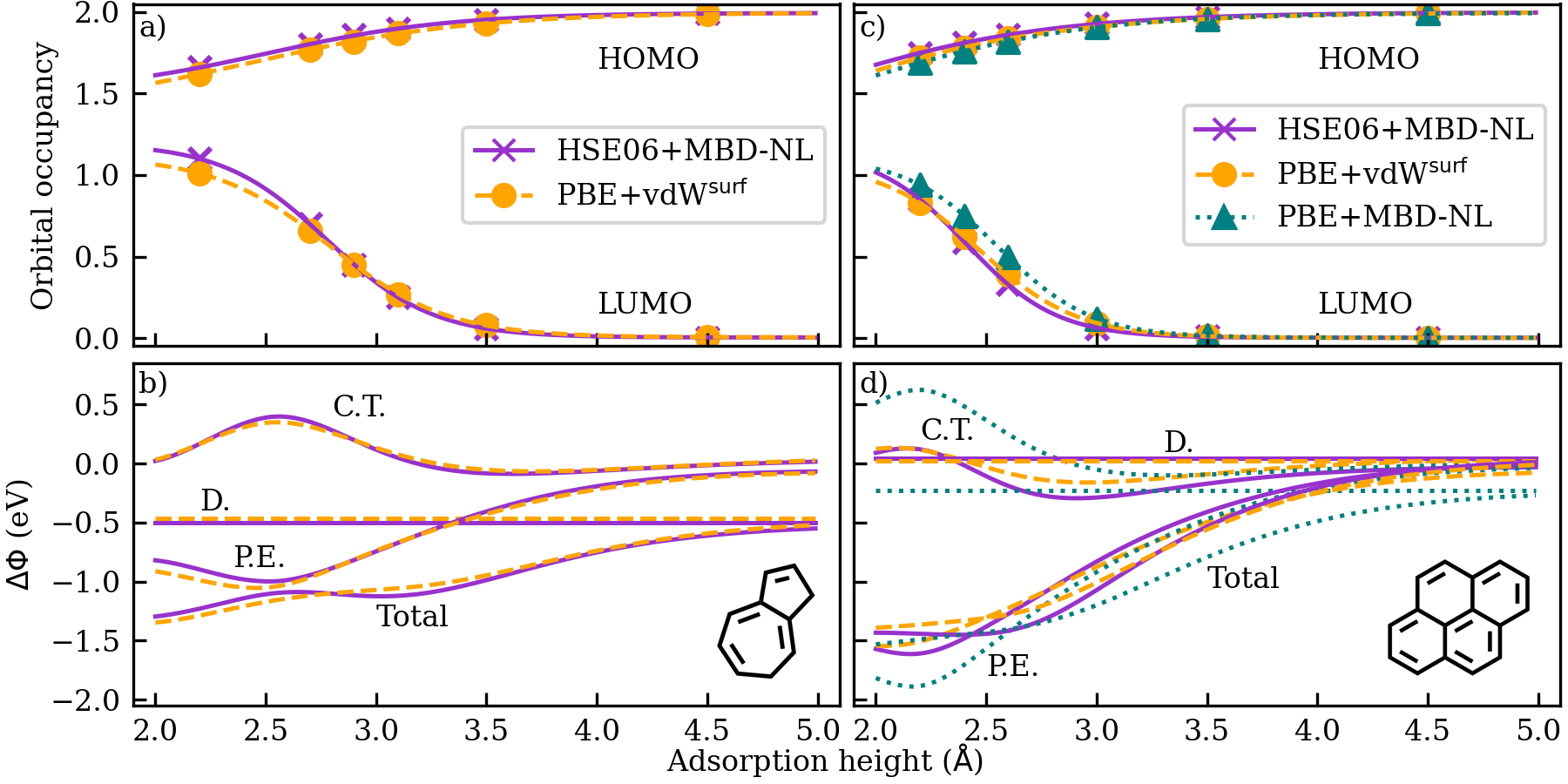}
    \caption{a,c) Frontier molecular orbital occupancies for HSE06+MBD-NL (purple solid lines and crosses), PBE+vdW$^{\mathrm{surf}}$ (orange dashed lines and circles) and PBE+MBD-NL (teal dotted lines and triangles) at different adsorption heights for (a) azulene and (c) pyrene. Trend lines are added as a guide for the eye. b, d) Breakdown of the $\Delta\Phi$ contributions from charge transfer (C.T.), distortion of the adsorbate (D.) and the pillow effect (P.E.) for (b) azulene and (d) pyrene.}
    \label{fig:occupancy}
\end{figure*}

\paragraph*{Hybridisation and occupancy of frontier orbitals.}

To better understand the origin of the maxima in the $\Delta\Phi$ and dipole derivative curves (see previous section), the interaction and hybridisation between the adsorbate and substrate were examined through molecular orbital projected density of states (MODOS) calculations \cite{romaner2007modelling}. MODOS calculations were performed at various adsorption heights around the maxima of the dipole derivative curve for the six frontier molecular orbitals (FMOs) from HOMO-2 to LUMO+2 (\cref{Fig:MODOS_az}, \cref{Fig:MODOS_py}). In the limit of large molecule-surface separation, adsorbate-localised FMOs appear in the MODOS plot as a series of narrow peaks. As the adsorption height decreases, the FMO peaks start to broaden as the substrate and adsorbate start to interact. As the adsorption height further decreases, the broadening of the FMOs increases, and the single prominent peak is replaced by a series of lesser peaks. The smearing of the electron density of states across the energy range indicates hybridisation between the FMO and the bands of the substrate.

Based on the degree of hybridisation of the FMOs, HSE06 produces stronger hybridisation of the LUMO while PBE produces stronger hybridisation of the HOMO (\cref{Fig:MODOS_az}, \cref{Fig:MODOS_py}). To quantify these differences, orbital occupancies were calculated from the MODOS. As the adsorbate moves towards the surface, the population of the LUMO increases significantly, and the population of the HOMO decreases to a lesser degree. Depopulation of the HOMO indicates forward donation of charge to the substrate, while population of the LUMO indicates back-donation from the substrate. For azulene (\cref{fig:occupancy}a), the change in occupancy occurs most significantly between adsorption heights of 2.5 and \SI{3.5}{\angstrom}. The range of heights over which charge transfer occurs corresponds to the non-monotonic region of the work function curve (see \cref{fig:curves}e/f). Thus, maxima in the dipole derivative curve appear at heights where orbital populations and hybridisation change most strongly.
\\

\paragraph*{Contributions to the work function change.}

To quantify the extent to which different processes contribute to the change in $\Delta\Phi$, we consider three distinct components: distortion of the adsorbate, charge transfer, and the pillow effect \cite{zojer2019impact}.
(i) The dipole $\Delta\mu_{\mathrm{D.}}$ generated by the distortion of the adsorbate is the simplest contribution to treat. We assume that this dipole remains constant as the adsorbate moves towards the surface. (ii) The charge transfer between the molecule and the surface contributes an additional dipole moment, $\Delta\mu_{\mathrm{C.T.}}$, to the system. 
%
We approximate the charge transfer by the total change in occupancy (\cref{fig:occupancy}b) of the HOMO(-m), $\Delta p_h$, and LUMO(+n), $\Delta p_l$, taken as a point charge located at the adsorption height $z$ and screened by an equal and opposite charge at the image plane of the substrate, located at $z_{\mathrm{im}}$. This gives a charge-transfer dipole of
\begin{equation}
    \Delta\mu_{\mathrm{C.T.}}(z) = -e\,(z - z_{\mathrm{im}})\,\big(\Delta p_l(z) + \Delta p_h(z)\big),
\end{equation}

(iii) The final contribution comes from the pillow effect. For metals, the electron density is delocalised throughout the substrate. At the surface, the nuclear charge decays rapidly, whereas the electron density decays more slowly, extending beyond the surface \cite{hofmann2021first, lang1970theory, lang1971theory}. As the adsorbate approaches the surface, Pauli repulsion pushes this density back into the metal, reducing the dipole. We obtain this contribution by subtracting the other two contributions from the total change in dipole moment,
\begin{equation}
    \Delta\mu_{\mathrm{P.E.}} = \Delta\mu - \Delta\mu_{\mathrm{D}} - \Delta\mu_{\mathrm{C.T.}},
\end{equation}
which also absorbs any effects not captured by (i) and (ii). The most significant of these neglected terms is the dipole induced by the polarisation electron density of the adsorbate in an equal-and-opposite response to the pillow effect.
The overall dipole moment relates directly to a change in the work function by the Helmholtz equation:\cite{wagner2019quantitative, schulman1932surface}
\begin{equation}
    \Delta\Phi = -\frac{e\Delta\mu}{A\varepsilon_0}
\end{equation}
for a surface of area $A$ (\cref{Tab:Coverage}). 

The contributions of the three effects to $\Delta \Phi$ are broken down for azulene and pyrene (\cref{fig:occupancy}).
For azulene, the distortion dipole provides a significant contribution to $\Delta\Phi_{\mathrm{D.}}$ of approximately \SI{-0.5}{eV}. We observe that charge transfer occurs mainly in the 2.5--\SI{3.5}{\angstrom} range (\cref{fig:occupancy}a), leading to a maximal $\Delta\Phi_{\mathrm{C.T.}}$ of approximately \SI{0.5}{\electronvolt}. HSE06 yields (compared to PBE) more charge transfer to the LUMO (\cref{fig:occupancy}a), but a slightly weaker pillow effect (\cref{fig:occupancy}b).
In the case of pyrene (\cref{fig:occupancy}d), there is no meaningful $\Delta\Phi_{\mathrm{D.}}$ contribution, as it remains flat. Charge transfer is also small, leaving $\Delta\Phi$ dominated by the pillow effect.
The contributions to $\Delta\Phi$ can be seen in the turning points of the dipole derivative curves (\cref{fig:curves} g,h) above. Starting from the large separation limit, only the pillow effect contributes to the dipole. As the adsorbate moves towards the surface, the first minimum marks the onset of charge transfer, particularly the forward donation to the adsorbate. The maximum that follows this marks the point at which all charge transfer is essentially complete, where moving closer to the surface reduces the dipole by decreasing the separation from the image charge in the substrate. As the adsorption height decreases further, the final minimum is observed at the onset of the polarisation of the adsorbate electron density.

The two functionals are qualitatively similar, though HSE06 has stronger forward donation to the adsorbate and weaker back donation to the substrate. Only the PBE+MBD-NL method shows a different behaviour, namely moderate distortion of the adsorbate and unexpectedly large charge transfer in the 2.2--\SI{3.2}{\angstrom} range. The anomalous charge transfer behaviour is best seen in $\Delta\Phi_{\mathrm{C.T.}}$ in \cref{fig:occupancy}d, which exhibits a more prominent maximum than other DFT+vdW combinations for pyrene, with this maximum closer to the surface than the C.T. maximum observed for azulene. 

\subsection{Artefacts arising from certain combinations of DFT and vdW corrections}\label{sec:res_art}

Having described how chemisorbed and physisorbed molecules modify the electrostatic properties of the surface, we turn our attention specifically to how DFT+vdW descriptions can lead to artefacts.\\

\paragraph*{Formation energy artefacts.}

In \cref{fig:curves}, we observed artefacts in the formation energy curves in the form of deviations from the expected Lennard-Jones shape. The largest such artefacts are found in the binding force curves of the chemisorbing molecules when using vdW$^{\mathrm{surf}}_{\mathrm{(SC)}}$, centred around an adsorption height of \SI{3.2}{\angstrom} (\cref{fig:curves}c II). Artefacts also appear in the MBD-NL curves at approximately \SI{2.8}{\angstrom} and the D3 curves around \SI{2.4}{\angstrom}, although they are not as prominent as the aforementioned. 
In physisorbed molecules, these artefacts are not as evident. However, pyrene is a notable exception. When its formation energy curve is computed with PBE+MBD-NL, the curve's shape is strongly anharmonic, and the adsorption height is significantly underestimated (\SI{2.43}{\angstrom})(\cref{fig:curves}b III, \cref{sec:dis_an_ad}). We discuss this ``incorrect adsorption'' later.

\begin{figure}[t]
    \centering
    \includegraphics[width=3in]{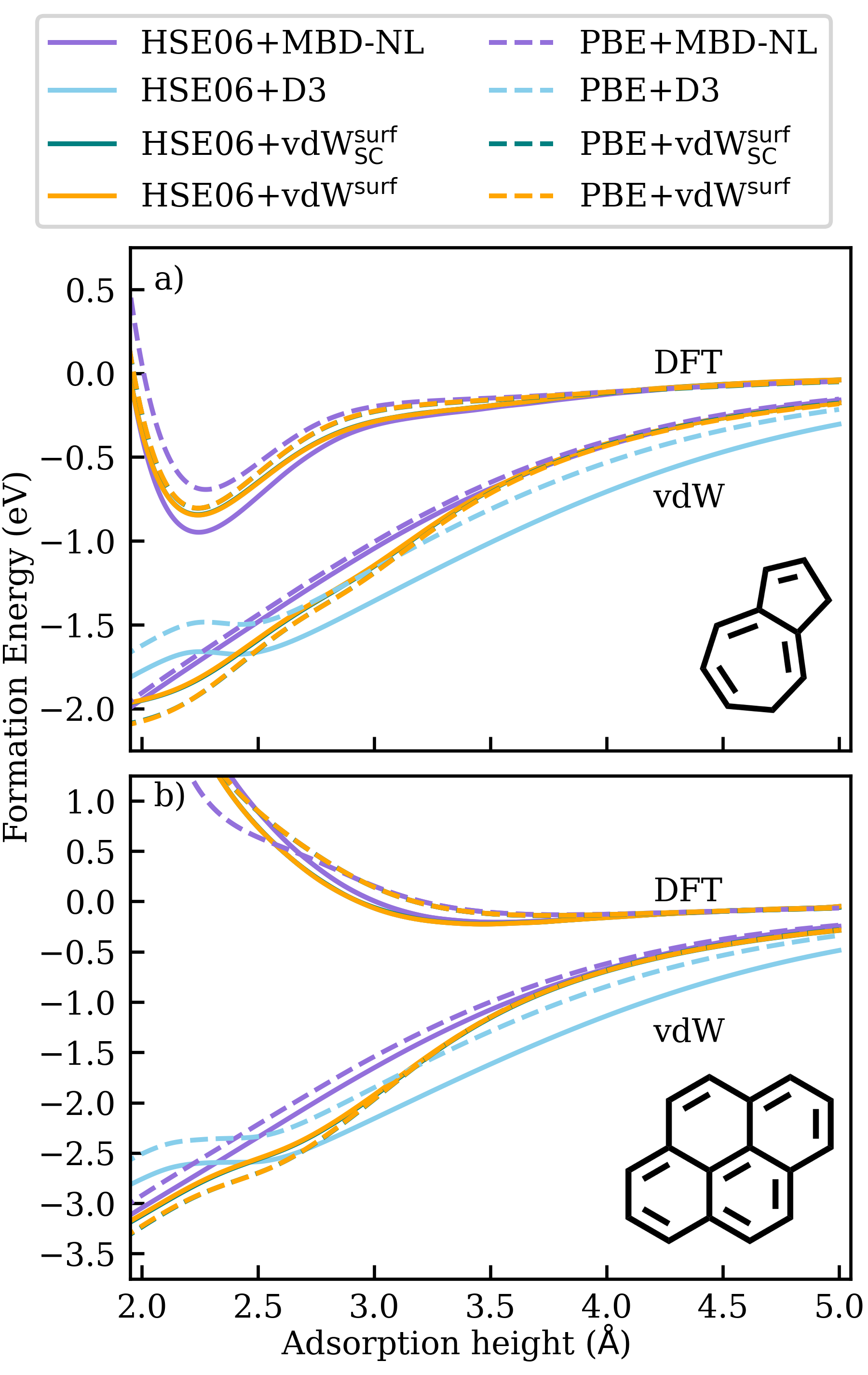}
    \caption{The formation energy curves for the distorted adsorption geometry a) azulene and b) pyrene on Cu(111) separated into the short-range exchange-correlation functional (DFT) and long-range dispersion correction (vdW) contributions; Curves obtained with vdW$^{\mathrm{surf}}_{\mathrm{(SC)}}$ lie below those with vdW$^{\mathrm{surf}}$. For contributions to the formation energy curves of naphthalene and azupyrene, see \cref{Fig:DFT+vdW}.}    
    \label{fig:deconv}
\end{figure}

The formation energy curves can be disentangled into the separate DFT and vdW contributions to reveal their isolated effects. For azulene (\cref{fig:deconv}a), the respective contributions from the functionals are similar, although HSE06 is more attractive at all adsorption heights with a smoother decay above \SI{3.0}{\angstrom}. For pyrene (\cref{fig:deconv}b), HSE06 is more attractive at and above the equilibrium adsorption height, but is more repulsive at short range. The different dispersion correction contributions show common trends along the formation energy curves of azulene and pyrene: MBD-NL leads to a constant sign of curvature and a monotonic decrease in energy in the considered adsorption height regime. Conversely, D3 is the only correction that shows a local minimum in the vdW contribution. Different dependencies of the dispersion corrections with respect to adsorption height, particularly around the onset of the attractive interaction of the functional, produce kinks of varying sizes and at varying heights.

Finally, we note that computing formation energy curves through a rigid translation of the gas-phase adsorbate (method two) alleviates the artefacts (\cref{Fig:Flat}). Performing constrained geometry optimisations at each height (method three) leads to numerical instabilities in these curves (\cref{Fig:Full_BE}) due to the finite tolerances in the convergence processes.

\paragraph*{Incorrect adsorption.}

We find that certain combinations of system and computational methods produce unphysical behaviours, specifically the PBE+MBD-NL description of the adsorption of pyrene. Compared with experiment and the other DFT+vdW methods, it yields significant deviations in adsorption heights, formation energies and work function changes. The origin of this behaviour is apparent from the formation energy curves (\cref{fig:curves}b). Most methods yield curves of similar shape, with a single shallow well and a minimum at \SIrange{2.8}{3.0}{\angstrom}. In contrast, the PBE+MBD-NL curve is strongly anharmonic, with its minimum shifted closer to the surface (\SI{2.43}{\angstrom}).
Separation of the formation energy into short- and long-range contributions (\cref{fig:deconv}b) reveals no unusual behaviour in the MBD-NL contribution, retaining the same general shape for the other adsorbates. Instead, the anomaly lies in the PBE term, which is too attractive in the short range (around \SI{2.5}{\angstrom}) compared to the other methods.
This coincides with a considerably distorted adsorbate (distortion energy is at least 15 times larger than for other methods; see \cref{Tab:Distort}), which is unphysical for a physisorbed molecule.
This unphysical behaviour is also observed in the orbital occupancy and work function change (\cref{fig:occupancy}c, d), in the form of an anomalously large charge transfer and $\Delta\Phi_{\mathrm{C.T.}}$ at short range.
When the pyrene molecule is constrained to remain in its gas-phase geometry during adsorption (method 2), these artefacts largely disappear (\cref{Fig:Flat}d). Nevertheless, the artefacts point to an imbalance between PBE and the long-range vdW correction.

\section{Discussion}

The comparison of chemisorbed and physisorbed molecules leads to four key observations: 
(i) Predicted heights of chemisorbed systems (azulene and azupyrene) from different computational methods are in good agreement with each other and with experiment, while computed heights of physisorbed molecules (naphthalene and pyrene) differ substantially by method and systematically underestimate experiment.
(ii) Changes in the work function are overestimated (by magnitude) across the board. For physisorbed molecules, this error scales with the error in adsorption height; for chemisorbed molecules, it persists despite accurate heights and depends primarily on the choice of functional.
(iii) Formation energy and binding force curves exhibit kinks and anomalously anharmonic shapes.
(iv) Certain combinations of functional and dispersion correction can produce qualitatively wrong adsorption behaviour, most notably for pyrene with PBE+MBD-NL, which yields a distorted adsorbate, spurious charge transfer, and an artificially low adsorption height.
In the following, we first rationalise (i) and (ii) in terms of the distinct contributions to the formation energy and to $\Delta\Phi$ for the two adsorption regimes (\cref{sec:dis_ch_ph}), before discussing the origin of the artefacts in (iii) and (iv).

\subsection{Chemisorption and physisorption
\label{sec:dis_ch_ph}}

\paragraph*{Chemisorption}

For azulene and azupyrene, the functionals alone yield well-defined minima in adsorption height (\cref{fig:deconv}a).
%
%
Dispersion corrections act as a smooth attractive potential, reducing the adsorption height by less than \SI{0.1}{\angstrom}.


This structural robustness does not carry over to $\Delta\Phi$, which varies over more than \SI{250}{\milli\electronvolt}.
Three effects govern $\Delta\Phi$: adsorbate distortion, charge transfer, and the pillow effect.
The dipole created through adsorbate distortion shows little dependence on the functional computation method.
Conversely, charge transfer and the pillow effect differ substantially. This is due to differences in predicted orbital occupancy and adsorbate-substrate hybridisation (\cref{fig:occupancy}, \cref{Fig:MODOS_az}), which is primarily governed by the functional: HSE06 yields stronger hybridisation and population of the LUMO, while PBE shows stronger depopulation of the HOMO. Overall, HSE06 yields more charge transfer combined with a weaker pillow effect. We attribute this to different level alignment of the frontier orbitals relative to the Fermi level, as expected from the reduced self-interaction error of the hybrid functional.

\paragraph*{Physisorption}

For the physisorbed molecules, the computational methods struggle across all predicted properties.
The adsorption height is the main origin of the errors in the electronic properties, where predicted adsorption heights systematically underestimate experiment.
In contrast to the chemisorbed molecules, the exchange-correlation contribution does not exhibit a well-defined potential well and is repulsive at (almost) all adsorption heights.
The location of the adsorption minimum is therefore controlled by the balance between the dispersion correction and the functional.
As such, different combinations lead to a scattering of adsorption heights.

Moreover, the systematic underestimation of the heights may point to a deeper issue: adsorption geometries and/or mechanisms may be more complex. This theory was hypothesised to explain the Cu(111)-benzene system \cite{willenbockel2014interacting}, where multiple adsorption geometries at different heights and tilts were required to fit the range of experimental results. More complex adsorption structures, such as those at step edges, could be a more general feature of physisorption.

The scatter in adsorption heights propagates to the electronic properties. In physisorbed systems, the change in the work function arises mainly from the pillow effect. Because the suppression of the electron-density overspill is strongly height-dependent (\cref{fig:occupancy}d), the scatter in adsorption heights translates directly into a scatter in $\Delta\Phi$, and the error against the experimental change in the work function depends almost linearly on the adsorption height (\cref{fig:minima}).



\subsection{Kinks and anharmonicity in the formation energy curves
\label{sec:dis_kinks}}

The kinks in the binding force curves (\cref{fig:curves}) arise because the formation energy is the sum of two contributions (exchange-correlation functional and dispersion correction) whose curvature changes at different heights. The functional contribution changes curvature where hybridisation and charge transfer set in. These artefacts are alleviated when the gas-phase geometry is translated instead (\cref{Fig:Flat}), so they are strongly affected by the distorted adsorption geometry and the associated charge rearrangement. 
The dispersion contribution changes curvature where its damping becomes effective (\cref{fig:deconv}). Since each dispersion correction is damped differently, the kinks appear at different heights.

The same interplay determines the anharmonicity of the wells. D3, the only correction with a minimum in its own contribution, yields the most harmonic potentials. Anharmonicity directly affects finite-temperature adsorption heights and vibrational properties, so these differences matter beyond the equilibrium structure. The most severe case, the strongly anharmonic PBE+MBD-NL curve for pyrene, is discussed below.

\subsection{Anomalous adsorption
\label{sec:dis_an_ad}}

Certain combinations of functional and dispersion correction can produce qualitatively wrong adsorption behaviour. With PBE+MBD-NL, pyrene adsorbs at \SI{2.43}{\angstrom}, a height more typical of chemisorption rather than physisorption. At this height, the molecule hybridises with the substrate, undergoes significant charge transfer, and distorts (\cref{fig:occupancy}c,d; \cref{Tab:Distort}). 
We attribute this behaviour to insufficient short-range repulsion in PBE+MBD-NL, which forces pyrene to approach the surface sufficiently closely for meaningful hybridisation and charge transfer to occur. This hybridisation prompts the molecular distortion. 
Neither component alone is responsible: PBE combined with other dispersion corrections, and MBD-NL combined with HSE06, both yield physisorbed geometries. 
When the gas-phase geometry is translated rigidly instead, the anomaly largely disappears (\cref{Fig:Flat}d). This suggests that PBE+MBD-NL stabilises a distorted, chemisorption-like local minimum that is not accessible to the undistorted molecule. 
The behaviour of pyrene is, thus, a warning regarding unbalanced combinations of functional and dispersion correction. While the rigid formation energy shift is an artificial way to exemplify the artefacts, they will become relevant during finite temperature dynamics of adsorbates, when molecules explore distorted geometries during sampling. 

The sensitivity of prediction results on certain combinations of functionals with long-range dispersion corrections can be reduced when the effective potential includes contributions from both the functional and the long-range dispersion corrections and both contributions are consistent with the total electron density of the system \cite{khabibrakhmanov2023universal, khabibrakhmanov2025accurate}.

\section{Conclusions}

The correct choice of density functional and dispersion correction is crucial when modelling hybrid inorganic/organic interfaces.
We have compared combinations of PBE and HSE06 with the vdW$^{\mathrm{surf}}_{\mathrm{(SC)}}$, D3 and MBD-NL dispersion corrections for two chemisorbed and two physisorbed aromatic molecules on Cu(111), considering both equilibrium properties and full formation energy curves.

For the chemisorbed molecules, all methods agree closely on the adsorption height and reproduce experiments. 
However, the corresponding work function changes differ by several hundred meV and are systematically more negative than in experiment. 
The work function results from partially cancelling contributions of molecular distortion and charge transfer as well as the pillow effect, and is therefore highly sensitive to the functional.
HSE06 yielded more charge transfer, but a weaker pillow effect than PBE, while the choice of methods has little effect on molecular distortion.
As such, an accurate adsorption structure is not sufficient to accurately describe the electronic properties.

For the physisorbed molecules, all methods underestimate the adsorption height and scatter considerably. 
The work function change is mainly height-driven, showing a similar scatter and being systematically more negative than in experiment.
The change in work function for such molecules is dominated by the pillow effect, with HSE06 having a stronger effect than PBE.

Some combinations of functional and dispersion correction are unbalanced at different adsorption heights, particularly PBE+MBD-NL at short-range for pyrene.
These methods yield formation energy curves with unphysical kinks and anharmonicity for both physisorbed and chemisorbed systems.
In the most extreme case, PBE+MBD-NL predicts a somewhat chemisorption-like, distorted adsorption geometry for pyrene.

Overall, HSE06+MBD-NL provides the most consistent description across both adsorption regimes, yielding consistently low errors against a range of experiments, albeit without producing the lowest outright error on any given metric.
However, the accuracy of predicted structure and electronic properties of organic/inorganic interfaces is still unsatisfactory, particularly in the case of physisorbed molecules, and further work on self-consistent long-range corrected density functional approximations is required.

\section*{Data Availability}
The data supporting this research are openly available in the NOMAD database \url{https://doi.org/10.17172/nomad.pskp-cb7w}.

\section*{Acknowledgments}
RJM acknowledge financial support from The Leverhulme Trust through a Research Project Grant (RPG-2023-192) and through an Alexander von Humboldt Professorship, awarded by the Alexander von Humboldt Foundation and funded by the German Federal Ministry of Research, Technology and Space (BMFTR).

We acknowledge the EuroHPC Joint Undertaking for awarding this project access to the EuroHPC supercomputer LUMI, hosted by CSC (Finland) and the LUMI consortium through a EuroHPC Regular Access call (EHPC-REG-2023R03-123). 
Computational resources were provided by the EPSRC-funded HEC Materials Chemistry [EP/L000202/1, EP/R029431/1] and the HPC-CONEXS [EP/X035514/1] consortia for access to the ARCHER2 UK National Computing Service (https://www.archer2.ac.uk) \cite{beckett2024archer2}.

We thank David Duncan and Benedikt Klein for fruitful discussions and private communication of unpublished experimental data.

\bibliography{bibliography}

\end{document}